\documentclass[12pt]{article}
\usepackage{a4,amsmath,epsfig,amssymb}
\usepackage[latin1]{inputenc}
\usepackage{graphicx}
\usepackage{caption}
\usepackage{subcaption}
\usepackage{feynmp}
\begin{document}
\bigskip\bigskip

\begin{center}
{\large \bf An Approach to Time Reversal} 
\end{center}
\vspace{8pt}
\begin{center}
\begin{large}

E.~Di Salvo$^{a,b,c,}$\footnote{disalvo@ge.infn.it}
and
Z.~J.~Ajaltouni$^{a,}$\footnote{ziad@clermont.in2p3.fr}
\end{large} 

\bigskip
$^a$ 
Laboratoire de Physique de Clermont - UCA \\
4 Av. Blaise Pascal, TSA60026, F-63178 Aubi\`ere Cedex, France\\

\noindent  
$^b$ 
Dipartimento di Fisica 
 Universit\'a di Genova \\
Via Dodecaneso, 33, 16146 Genova, Italy 
 
\noindent  
$^c$
I.N.F.N. - Sez. Genova,\\
Via Dodecaneso, 33, 16146 Genova, Italy \\  

\noindent  

\vskip 1 true cm
\end{center} 
\vspace{1.0cm}

\vspace{6pt}
\begin{center}{\large \bf Abstract}

We split the time reversal operator into the product of a linear and an anti-linear one, which presents some advantages in the study of time reversal. Moreover, we introduce a suitable correlator, in regard to which we prove a theorem for time reversal invariant processes. Successively, we extend the result to time reversal violation. Applications are shown, both in scattering or collision processes and in decays. In particular, an advantageous method for detecting possible TRV in some non-leptonic decays is suggested.

\end{center}

\vspace{10pt}

\centerline{PACS numbers: 13.30.Ce, 12.15.-y, 12.60.-i}

\vspace{10pt}

\centerline{Keywords: Time Reversal, T-odd Observables}

\newpage

\section{Introduction}
The violation of time reversal invariance (TRV) is a very intriguing and topical argument in physics, as witnessed by the numerous papers devoted to the subject, for example refs. \cite{lya} to \cite{wa}. This violation is detected in various decays of heavy hadrons, according the Standard Model (SM)\cite{km}, but there are reasons for believing that it could be verified also out of that model, which amounts to looking for new physics. Then, several methods were elaborated for revealing TRV\cite{MD,nak}, or equivalently CP violation\cite{dnz}-\cite{htv}, according to the CPT theorem\cite{grb}, which holds for any local field theory, at not too high energies\cite{lwu}. 

Therefore, it is worth examining in detail some properties of the time reversal operator, denoted as $T$. The  application of this operator to a given observable has two consequences: 

a) it inverts the spins and the momenta of the particles; 

b) it interchanges the initial state with the final one. 

Then we propose to write $T$ as a product of two operators, {\it i. e.}, 

\begin{equation}
T = K \hat{T}, \label{rt} 
\end{equation}
where $\hat{T}$ is a linear and unitary operator that performs the transformation a), while $K$, anti-linear and anti-unitary, realizes b). This splitting, which to the authors' knowledge was never adopted explicitly, appears very useful for studying the effects of $T$ on some of the observables relative to an evolving system, both under time reversal invariance\cite{WA} (TRI) and in case of TRV. These observables consist essentially of polarizations of final (spinning) particles, or asymmetries in angular distributions; then, defining a set of suitable final states, such observables can be regarded as correlators between two of these states.

Especial attention deserves the operator $\hat{T}$, which was introduced for the first time by DeRujula {\it et 
al.}\cite{der0,der}. As stated before, it is linear and unitary and has eigenvalues $\pm1$, like parity inversion and charge conjugation. Therefore, an observable is defined as T-even or T-odd, according as to whether it is associated to the positive or negative eigenvalue of $\hat{T}$. 

In particular, the T-odd effects\cite{bll,gbg,bcni,bmp,lga,bso} are of the second order in the coupling constant\cite{der}; they are related to the spin-orbit interaction, to the interference between one-photon and two-photon exchange in $e^+ e^-$ elastic collisions\cite{der} and to twist-3 terms in semi-inclusive deep inelastic scattering and in Drell-Yan process\cite{lga}. As a consequence of this effect, one expects to observe a transverse polarization of the final spinning particles; in some cases, it is detected experimentally. 

Furthermore, the operator $\hat{T}$ induces, under given conditions, pairs of complementary T-even and a T-odd observables. This was already outlined by other authors\cite{wa} in the case of non-leptonic weak decays. Here we prove a theorem, which extends this splitting to any situation of TRI and, as a corollary, of TRV. We exemplify our results in the cases of scattering and collisions and of decays. Especially, we find that, under some particular conditions, a possible TRV can be detected without comparing them with the CP-conjugated reactions, not only for semi-leptonic decays, but also for non-leptonic ones. 

In Sect. 2, we introduce the correlators between two final states and deduce some of their properties under TRI and also on TRV. Then we exemplify some applications of our results, both to scattering and collision processes (Sect. 3) and to decays (Sect. 4), with a particular attention to TRV. Last, we draw a short conclusion in Sect. 5.

\section{ Time-Reversal Constraints on Observables}

We deduce some consequences of the time reversal operator on given observables involved in the evolution of a system, typically polarizations or asymmetries. To this end, we introduce operators ${\cal O}$, related to the evolution, and consider a particular set of intermediate or final states - typically spin states - such that the relative observables can be regarded as correlators between two of them, {\it i. e.},
\begin{equation}
O = \langle f_2|{\cal O}|f_1\rangle. 
\end{equation}
As we shall see in a moment, the two states may coincide for T-even ${\cal O}$, but they must be different for T-odd ones; this will be clarified thanks to the specific examples that we shall illustrate in the next two sections. 

\subsection{Correlators}

The evolution from a state $|i\rangle$ to a state $|f\rangle$ is described by the ${\cal S}$-matrix, which can be split into a T-even and a T-odd component, {\it i. e.},
\begin{equation}
{\cal S} = {\cal S}_e+{\cal S}_o, ~~ \mathrm{with} ~~ {\cal S}_{e(o)}=\frac{1}{2}({\cal S}\pm
\hat{T}^\dagger {\cal S}\hat{T}). \label{teo0}
\end{equation}
It is immediate to verify that
\begin{equation}
\hat{T}^\dagger {\cal S}_e\hat{T} = {\cal S}_e, \ ~ \ \hat{T}^\dagger {\cal S}_o\hat{T} = -{\cal S}_o, \label{teo1}.
\end{equation}
For later convenience, we set ${\cal S}_o$ = $i{\overline{\cal S}}_o$. Then, dropping the bar on ${\overline{\cal S}}_o$, we define the amplitudes
\begin{equation}
g_{le} =\langle f_l|{\cal S}_e|i\rangle, ~~ g_{lo} =i\langle f_l|{\cal S}_o|i\rangle, ~~ l=1,2, \label{defs}
\end{equation}
and the operators
\begin{equation}
{\cal O}_{1e} = \frac{1}{2}({\cal H}_{1e}+{\bar{\cal H}_{1e}}),  ~~~  {\cal O}_{2e} = \frac{1}{2}({\cal H}_{2e}+{\bar{\cal H}_{2e}}) ~~~ \mathrm{and} ~~~ {\cal O}_o = \frac{1}{2}({\cal H}_o + {\bar{\cal H}_o}), \label{teo1}
\end{equation}
with 
\begin{eqnarray}
{\cal H}_{1e} &=& {\cal S}_e|i\rangle \langle i|{\cal S}_e^\dagger, \ ~~~ \
{\cal H}_{2e} = {\cal S}_o|i\rangle \langle i|{\cal S}_o^\dagger, \ ~~~ \ 
{\cal H}_o = +\frac{i}{2}[{\cal S}_o|i\rangle \langle i|{\cal S}_e^\dagger -
{\cal S}_e|i\rangle \langle i|{\cal S}_o^\dagger], \nonumber
\\
{\bar{\cal H}_{1e}} &=& {\cal S}_e^\dagger |i\rangle \langle i|{\cal S}_e, \ ~~~ \ 
{\bar{\cal H}_{2e}} = {\cal S}_o^\dagger |i\rangle \langle i|{\cal S}_o, \ ~~~ \ 
{\bar {\cal H}_o} = -\frac{i}{2}[{\cal S}_o^\dagger |i\rangle \langle i|{\cal S}_e -{\cal S}_e^\dagger |i\rangle \langle i|{\cal S}_o]. \label{op1}
\end{eqnarray}
We also define the correlators 
\begin{equation}
O_{1(2)e} = \langle f_2| {\cal O}_{1(2)e} |f_1\rangle  \ ~~~ \ \mathrm{and} \ ~~~ \ O_o = 
\langle f_2|{\cal O}_o |f_1\rangle. \label{corr}
\end{equation}

\subsection{Time Reversal Invariance}

We prove the following

{\it Theorem:} ''If ${\cal S}_e$ and ${\cal S}_o$ are time reversal invariant (TRI), the correlators $ O_{1(2)e}$ and $O_o$ read as
\begin{equation}
O_{1e} = \Re (g_{1e} g_{2e}^*), ~~ O_{2e} = \Re (g_{1o} g_{2o}^*), ~~  O_o = i\Im (g_{1o} g_{2e}^*)''. \label{teo2}
\end{equation} 

{\it Proof.}

TRI implies\cite{ms}
\begin{equation}
T {\cal S}_{e(o)} T^\dagger = {\cal S}_{e(o)}^\dagger \ ~~~ \ \leftrightarrow \ ~~~ \ \langle f|{\cal S}_{e(o)}|i\rangle = \langle i_T|{\cal S}_{e(o)} |f_T\rangle. \label{trin}
\end{equation}
Here $|f\rangle$ denotes generically an intermediate or final state and the suffix $T$ indicates inversion of spins and momenta. But
\begin{equation}
\langle i_T|{\cal S}_{e(o)} |f_T\rangle = \langle i|\hat{T}^\dagger {\cal S}_{e(o)} \hat{T} |f\rangle = \pm \langle i|{\cal S}_{e(o)} |f\rangle. 
\end{equation}
Therefore
\begin{equation}
\langle f|{\cal S}_{e(o)}|i\rangle = \pm \langle i|{\cal S}_{e(o)}|f\rangle, \label{ti1}
\end{equation}
whence, taking into account also the Hermiticity of the operators ${\cal H}$, it follows that
\begin{eqnarray}
\langle f_2|{\cal H}_{1(2)e}|f_1\rangle &=& \langle f_1|{\bar{\cal H}_{1(2)e}}|f_2\rangle^* = 
\langle f_1|{\cal H}_{1(2)e}|f_2\rangle, \nonumber 
\\ 
\langle f_2|{\cal H}_o|f_1\rangle &=& \langle f_1|{\bar{\cal H}_o}|f_2\rangle^* = 
-\langle f_1|{\cal H}_o|f_2\rangle. \label{htri}
\end{eqnarray}

Then, according to Eqs. (\ref{htri}) and to the relations (\ref{teo1}), 
\begin{eqnarray}
2\langle f_1|{\cal O}_{1(2)e}|f_2\rangle &=& \langle f_1|{\cal H}_{1(2)e}|f_2\rangle + \langle f_1|{\bar{\cal H}}_{1(2)e}|f_2\rangle = \nonumber
\\
\langle f_1|{\cal H}_{1(2)e}|f_2\rangle &+& \langle f_1|{\cal H}_{1(2)e}|f_2\rangle^* = 2\Re\langle f_1|{\cal H}_{1(2)e}|f_2\rangle \label{cale},
\\ 
2\langle f_1|{\cal O}_o|f_2\rangle &=& \langle f_1|{\cal H}_o|f_2\rangle + \langle f_1|{\bar{\cal H}}_o|f_2\rangle = 
\nonumber
\\
\langle f_1|{\cal H}_o|f_2\rangle &-& \langle f_1|{\cal H}_o|f_2\rangle^* =
2i\Im\langle f_1|{\cal H}_o|f_2\rangle \label{calo}
\end{eqnarray}
This yields Eqs. (\ref{teo2}), in view of the definitions (\ref{defs})and (\ref{teo1}), which completes the proof of the theorem. In this connection, it is interesting to note that TRI implies the reality condition for $O_e$ and $-iO_o$: the T-even observable ${\cal O}_e$ and the T-odd one ${\cal O}_o$ have to be regarded as complementary\cite{wa}. Moreover, $O_e$ and $O_o$ are respectively even and odd for the exchange between $|f_1\rangle$ and $|f_2\rangle$, which
implies that $O_o$ vanishes if $|f_1\rangle$ = $|f_2\rangle$. This last condition implies that the T-odd observables may be washed out by a sum over final states, so that we have T-even quantities without any T-odd counterpart; this will be exemplified in the next two sections.

Note also that, although $S$ $\neq$ $S^\dagger$, it often occurs that 
\begin{equation}
\langle f|S|i\rangle = \pm \langle f|S^\dagger|i\rangle. \label{simpl}
\end{equation}
For example, the typical expression of the evolution operator ${\cal S}$ in field theory is
\begin{equation}
{\cal S}=\exp\left[-i\int d^4x {\cal L}(x)\right] = \sum_0^\infty \frac{1}{n!}\left[-i\int d^4x {\cal L}(x)\right]^n,
\end{equation}
where ${\cal L}(x)$ is a Lagrangian density. A given process in QED, in the electroweak theory and in pQCD involves even or odd powers of the expansion, but not both of them; this implies relation (\ref{simpl}), with the + sign with even powers and the - sign with odd ones. In this case, the expressions of the operators (\ref{teo1}) are considerably simplified: ${\cal O}_{1e}={\cal S}_e|i\rangle \langle i|{\cal S}_e$, {\it etc.}

\subsection{Time Reversal Violation}

Now we study a modification of the correlator in the case of time reversal violation (TRV). We consider, for example, the case when ${\cal S}_o$ is TRI and ${\cal S}_e$ has a TRV component:
\begin{equation}
{\cal S}_e = {\cal S}_{Ie} + {\cal S}_{Ve}, 
\end{equation} 
with ${\cal S}_{Ie}$ being TRI and ${\cal S}_{Ve}$ TRV. As for the latter operator, the most general equation compatible with the unitarity condition, and so as to include the case of TRI as a limit, reads as
\begin{equation}
T{\cal S}_{Ve}T^\dagger = {\cal S}_{Ve}^\dagger e^{-2i\psi}, \label{tv0}
\end{equation}
where $\psi$ is a given phase: for $\psi$ =0, it amounts to the first Eq. (\ref{trin}). This also implies, owing to the anti-linear character of $T$,
\begin{equation}
T^\dagger{\cal S}_{Ve}^\dagger T e^{2i\psi} = {\cal S}_{Ve}. \label{tv1}
\end{equation}
Then, 
\begin{equation}
e^{-i\psi}\langle f|{\cal S}_{Ve}|i\rangle = e^{i\psi}\langle i|{\cal S}_{Ve}|f\rangle, \ ~~~ \ 
e^{-i\psi}\langle f|{\cal S}_{Ve}^\dagger|i\rangle = e^{i\psi}\langle i|{\cal S}_{Ve}^\dagger|f\rangle. \label{tv3}
\end{equation} 
In this case, besides the operators defined above, one has to consider two TRV combinations, {\it i.e.}, 
\begin{equation}
{\cal O}_{Ve} = \frac{1}{4}[({\cal K}_e + {\bar{\cal K}}_e)  e^{-i\psi}+h.c.] 
~~~ \mathrm{and} ~~~ {\cal O}_{Vo} = \frac{1}{4}[({\cal K}_o + {\bar{\cal K}}_o) e^{-i\psi}+h.c.], \label{dfno}
\end{equation}
with 
\begin{equation}
{\cal K}_e = {\cal S}_{Ve}|i\rangle\langle i|{\cal S}_{Ie}^\dagger, ~~ {\bar{\cal K}}_e = {\cal S}_{Ve}^\dagger |i\rangle\langle i|{\cal S}_{Ie}, ~~ {\cal K}_o = -i{\cal S}_{Ve}|i\rangle\langle i|{\cal S}_o^\dagger, 
~~ {\bar{\cal K}}_o = i{\cal S}_{Ve}^\dagger|i\rangle\langle i|{\cal S}_o.
\end{equation}

Then, by applying Eqs. (\ref{tv3}), and taking the matrix elements of the Hermitian conjugated operators, we get    
\begin{eqnarray}
e^{-i\psi}\langle f_2|{\cal K}_e|f_1\rangle = e^{i\psi}\langle f_1|{\bar{\cal K}}_e|f_2\rangle = 
e^{-i\psi}\langle f_1|{\cal K}_e^\dagger|f_2\rangle^*,
\\
e^{-i\psi}\langle f_2|{\bar{\cal K}}_e|f_1\rangle = e^{i\psi}\langle f_1|{\cal K}_e|f_2\rangle = 
e^{-i\psi}\langle f_1|{\bar{\cal K}}_e^\dagger|f_2\rangle^*.  
\end{eqnarray}
Therefore, inserting these equations into (\ref{dfno}) yields  
\begin{equation}
\langle f_2|{\cal O}_{Ve}|f_1 \rangle = \langle f_1|{\cal O}_{Ve}|f_2\rangle = \Re(h_{1e}h_{2e}^* e^{-i\psi}), \label{trve}
\end{equation}
with 
\begin{equation}
h_{1e} = \langle f_1|{\cal S}_{Ie}|i\rangle, ~~ h_{2e} =\langle f_2|{\cal S}_{Ve}|i\rangle. 
\end{equation}
In the case when the TRV component is T-odd, an analogous reasoning leads to
\begin{equation}
\langle f_2|{\cal O}_{Vo}|f_1 \rangle = -\langle f_1|{\cal O}_{Vo}|f_2 \rangle = i\Im(h_{1o}g_{2e}^*e^{-i\psi}), \label{trvo} 
\end{equation}
with  
\begin{equation}
h_{1o} = \langle f_1|{\cal S}_{Vo}|i\rangle, ~~ g_{2e} =\langle f_2|{\cal S}_{Ie}|i\rangle. 
\end{equation}

\subsection{Remarks}

~~~~ 1) Pairs of complementary T-even and T-odd observables are present both in cases of TRI and of TRV; moreover, given an interference term of the type ${\cal I}$=$g^*h$, the T-even observables are proportional to the real part of ${\cal I}$, whereas the T-odd observables are proportional to the imaginary part of ${\cal I}$, independently of the time reversal properties. To conclude, we establish the following relationships:
\begin{equation}
\mathrm{T-even} \leftrightarrow \Re (g^*h), \ ~~~ \ \mathrm{T-odd} \leftrightarrow \Im (g^*h).
\end{equation}

In particular, the T-odd operator is characterized by a mixed product of the type
\begin{equation}
{\cal P}=V_1\times V_2\cdot V_3, \label{tmp}
\end{equation}
where the $V_i$ are momenta and/or spins of the particles involved in the process. Then 
\begin{equation}
{\cal O}_o = \sum_k {\bar{\cal O}}_{ek}{\cal P}_k,
\end{equation}
where ${\bar{\cal O}}_{ek}$ are T-even operators. The product (\ref{tmp}) gives rise to an asymmetry, possibly to a transverse polarization. 

2) In order to detect possible TRV, one has to study the CP-conjugated reactions, focusing especially on TRV observables. Indeed, these change sign owing to the CPT theorem, which amounts to substituting $\psi$ $\to$ $-\psi$. In this way, one can single out complementary T-even and T-odd CP violating observables\cite{wa}. 

3) Last, it is worth stressing that, in order to have a T-odd effect, whose importance we have illustrated in the present paper, the following conditions have to be fulfilled:

- Second order effects must be present\cite{der}, like spin-orbit interaction;

- The relative phase of the T-even amplitude to the T-odd one must be non-trivial.

In this connection, it is worth observing that the third Eq. (\ref{teo2}) coincides, up to a factor, with the T-odd component of the cross section to second order approximation, Eq. (1.7) of ref. \cite{der}. 
 
\section{Scattering and Collision Experiments}

Here we consider some applications of the results of the previous section to scattering and collision processes where electromagnetic and strong interactions are involved.
 
\subsection{General Formulae}

Consider a two-body reaction of the type
\begin{equation}
a b \to a' b', \label{sctr}
\end{equation}
like, {\it e. g.}, elastic or charge exchange scattering. For the sake of simplicity, we consider the case of $b$ and $b'$ spinless and $b$ and $b'$ spin-1/2 particles. In the center-of-mass frame, given a plane wave along the initial momentum of $a$, 
\begin{equation}
\Psi(\theta)= 4\delta(1-cos\theta)=\sum_{l=0}^{\infty} (2l+1)P_l(cos\theta),
\end{equation}
a scattering operator\cite{lal} reads as 
\begin{equation}
f=\alpha+\beta {\bf l}\cdot {\bf s}, \label{int} 
\end{equation}
where ${\bf l}$ is the orbital angular momentum of the $(a,b)$-system and ${\bf s}$ is the spin vector of $a$ and $a'$, such that $s$=$|{\bf s}|$ = $1/2$. This is a typical spin-orbit interaction, supported both by QED and QCD. We show in Appendix that
\begin{equation}
{\bf l}\cdot {\bf s} P_l(cos\theta)= i \hat{\bf n}\cdot {\bf s} P^1_l(cos\theta), \ ~~~~~~ \ \hat{\bf n}=\frac{{\bf p}\times{\bf p}'}{|{\bf p}\times{\bf p}'|} = (-\sin\phi \hat{\bf i}+\cos\phi \hat{\bf j}). \label{ifac}
\end{equation}
Here ${\bf p}$ and ${\bf p}'$ are respectively momenta of $a$ and $a'$, $\hat{\bf i}$ and $\hat{\bf j}$ are two mutually orthogonal unit vectors, perpendicular to ${\bf p}$, while $\phi$ is the azimuthal angle of ${\bf p}'$. 
Then the application of $f$ to the plane wave yields the scattering amplitude of the process (\ref{sctr}) in a given direction ($\theta, \phi$), {\it i. e.},
\begin{equation}
{\cal S}=f\Psi(\theta)=\sum_{l=0}^{\infty} (2l+1)[\alpha_l P_l(cos\theta)+i\beta_l
\hat{\bf n}\cdot {\bf s} P^1_l(cos\theta)].
\end{equation}
Then, taking the average over the spins, the differential cross section reads as
\begin{equation}
\frac{d\sigma}{d\Omega} \propto |A|^2+|B|^2\rho^2-\Im(AB^*)\hat{\bf n}\cdot {\bf P}_i. \label{dcs}
\end{equation}
Here
\begin{equation}
A= \sum_{l=0}^{\infty} (2l+1)\alpha_l P_l(cos\theta), \ ~~~~ \  
B= \sum_{l=0}^{\infty} (2l+1)\beta_l P^1_l(cos\theta), \ ~~~~ \ 
\rho^2 =\overline{(\hat{\bf n}\cdot {\bf s})^2}  
\end{equation}
and ${\bf P}_i$ is the initial polarization of $a$. The last term of Eq. (\ref{dcs}) is a T-odd observable, as results from the triple product
\begin{equation}
{\cal P}=\hat{\bf n}\cdot{\bf P}_i \propto{\bf p}\times{\bf p}'\cdot{\bf P}_i, \label{tpr}
\end{equation}
which characterizes a T-odd correlation in the process (\ref{sctr}). We remark that this term is non-trivial only if $A$ and $B$ have different phases. Moreover, it disappears if we integrate over the azimuthal angle. 

If ${\bf P}_i$ = $\pm\hat{\bf n}$, Eq. (\ref{dcs}) amounts to
\begin{equation}
\frac{d\sigma}{d\Omega}\propto|A|^2+ \frac{1}{4}|B|^2 \mp \Im(AB^*).\label{dcs1}
\end{equation}
 Then, even with unpolarized initial particles, we have a polarization along ${\hat{\bf n}}$, in agreement with parity conservation, as it is perpendicular to ${\bf p}$ and ${\bf p}'$; the T-odd correlation is given by the triple product ${\bf p}\times{\bf p}'\cdot {\bf s}$, contained in the first Eq. (\ref{ifac}). This polarization reads as 

\begin{equation}
{\bf P}_{s.o.}= {\hat{\bf n}}{\cal A}_{\hat{\bf n}}, ~~ \mathrm{with} ~~  {\cal A}_{\hat{\bf n}} =
-\frac{\Im(AB^*)}{|A|^2+ \frac{1}{4}|B|^2}. \label{pof}
\end{equation}  
${\cal A}_{\hat{\bf n}}$ = ${\bf P}_{s.o.}\cdot {\hat{\bf n}}$ is a T-odd asymmetry. This is produced by the different interaction that the particles undergo according to the spin orientation, in view of the second term of Eq. (\ref{int}). 
 
Before illustrating applications, two remarks are in order.

- It is worth reinterpreting the results just stated in the light of the formalism developed in the previous section. The three terms of Eq. (\ref{dcs}) correspond, respectively, to $O_{1e}$, $O_{2e}$ and $O_o$. We write the last one as
\begin{equation}
O_o = \langle \uparrow|{\cal C}_o|\downarrow \rangle +\langle \downarrow|{\cal C}_o|\uparrow \rangle,
\end{equation}
where ${\cal C}_o$ is some T-odd, Hermitian operator and $|\uparrow\rangle$ and $|\downarrow\rangle$ denote the possible spin orientations of the final electron with respect to a given quantization axis. Such states can be identified respectively as $|f_1\rangle$ and $|f_2\rangle$, which, in this case, must be different, due to the T-odd character of ${\cal C}_o$. The term $O_o$, that causes a coherent mixing of $|\uparrow\rangle$ and $|\downarrow\rangle$, corresponds to a non-diagonal element of the spin density matrix of particle $a$; it produces a polarization which is different than the initial one. Moreover, the factor of $i$ in Eq. (\ref{ifac}) compensates the imaginary unit in front of the third term of Eq. (\ref{teo1}). 

- The expressions, that we have just given about scattering of a spin 1/2 particle off a spinless one, can be generalized to the cases of both spinning interacting particles, along the lines of ref. \cite{lal} (See also ref. \cite{ldj}). This amounts to an application of the $L-S$ formalism\cite{jw,ch0} to two-body scattering. 
  
\subsection{Applications}

Here we recall some situations of strong or electromagnetic scattering or collisions where the T-odd effect is detected or even exploited.

A) Elastic electron scattering off nuclei\cite{lal,clda,ksl,dap,tsk}. 

The final electron beam is transversely polarized along the direction $\hat{\bf n}$, defined in Eq. (\ref{ifac}).

B) Pion-proton elastic scattering at intermediate energies. 

In this case, backward peaks are observed in the differential cross section; these are fitted by setting in Eq. (\ref{dcs})                     
\begin{equation}
A = A_0 P_{\lambda-1/2}(-cos\theta), \ ~~~~ \ B = B_0 P^1_{\lambda-1/2}(-cos\theta),
\end{equation}  
where $A_0$ and $B_0$ are real positive coefficients and $\lambda$ assumes complex values\cite{dis1,dis2,dis3}. 
The size of the corresponding asymmetry is about $\sqrt{B_0/A_0}$; it decreases with energy, running from $8\%$ down to $2\%$ in the $s$-interval 2.85-10.40 $GeV^2$, which corresponds to $p_{cm}$ $\sim 1-1.5$ $GeV/c$, with $p_{cm}$ being the momentum in the center-of-mass frame. The rather rapid drop of the effect is in agreement with Born's approximation, which holds for sufficiently high energies\cite{lal}. Furthermore, it is reasonable to assume that the scattering between strongly interacting particles produces asymmetries of the same order of magnitude.
 
   C) Inclusive production of transversely polarized hyperons:
\begin{equation}
p ~ Be ~~ \to ~~ \Lambda ~~ X\cite{bnce,hel}, ~~~~ e^+ ~ e^- ~~ \to ~~ Y~\bar{Y} ~~ X\cite{lga,guan,swe} \label{pbe}
\end{equation}

Furthermore, it is worth mentioning some experiments or proposals for scattering reactions, where, at not too high energies, transversely polarized hadrons could be produced.

- Exclusive reactions:
\begin{equation}
\gamma^{(*)} ~ p ~~ \to ~~ K^* ~ \Lambda\cite{Sch},
\end{equation}

- Semi-inclusive deep inelastic scattering\cite{col,ai,alx,dis5,dis6}:
\begin{equation}
e ~ p ~~ \to ~ e' ~ h ~~ X, ~~ \mathrm{with} ~ h ~ \mathrm{being ~ a ~ spinning ~ hadron.} \label{sidi}
\end{equation}

- Drell-Yan scattering\cite{fa,gu,dis4}:
\begin{equation}
p ~ p({\bar p}) ~~ \to ~~ \ell^+ ~ \ell^- ~~ X, ~~~ \mathrm{with} ~ \ell ~ = ~ e ~ \mathrm{or} ~ \mu. \label{drya}
\end{equation}
Note that in the reactions (\ref{pbe}), (\ref{sidi}) and (\ref{drya}), the formalism, that we have sketched in Subsect. 3.1, is not directly applicable: one has to recall the elementary processes which give rise to them, that is, respectively, $q ~ \bar{q} ~~ \to ~~ s ~ \bar{s}$, $e ~ q ~~ \to ~~ e' ~ q'$ and $q ~ \bar{q} ~~ \to ~~ \ell^+ ~ \ell^-$. More precisely, the T-odd interactions are well described by twist-3 terms\cite{lga}, which consist of the interference between the lowest order amplitude and the one-gluon exchange amplitude.
 
\section{Two-Body Decays} 

Consider a decay of the type
\begin{equation}
J ~~ \to ~~ a ~~ b, \label{dcy}
\end{equation}
where at least one of the decay products (say $a$) is spinning. In this case, the initial state $|i\rangle$ is the parent resonance $J$, $|f_1\rangle$ = $|J,M; \lambda_a, \lambda_b \rangle$ and $|f_2\rangle$ = $|J,M; \lambda'_a, \lambda'_b \rangle$, with $\lambda^{(')}_a$ and  $\lambda^{(')}_b$ being the helicities of $a$ and $b$ respectively. 
Also in this case, we have to do with spin dependent interactions, which determine the difference of phase according to the different quantum numbers of spin and orbital angular momentum. However, now we adopt the helicity formalism, whose amplitudes are related linearly to the $L-S$ ones and appear more suitable\cite{jw,ch0}. We deduce the expression of the polarization of particle $a$, with a particular reference to T-even and T-odd observables.

The spin density matrix of $a$ reads as
\begin{equation}
\rho^{s_a}_{\lambda_a\lambda'_a}=\frac{1}{2\pi J} \sum_{MM'} \rho^{J}_{MM'} \sum_{\lambda_b} {\cal D}^{J*}_{M\Lambda}(\Omega)
{\cal D}^J_{M\Lambda'}(\Omega) a^J_{\lambda_a\lambda_b} a^{J*}_{\lambda'_a\lambda_b}. \label{dmta}
\end{equation}
Here $\rho^{J}$ is the spin density matrix of the parent resonance $J$, $a^J$ the helicity decay amplitudes, ${\cal D}^J$ the Wigner rotation functions\cite{ch0}, $\Omega$ $\equiv$ $(\theta,\phi)$ denoting the direction of the momentum ${\bf p}_a$; last, $\Lambda^{(')}$ = $\lambda^{(')}_a-\lambda_b$.

\subsection{Components of Polarization}

The angular distribution and the polarization of $a$ read respectively as
\begin{equation}
I(\Omega)= Tr\rho^{s_a}, ~~ \mathrm{with} ~~ \int d\Omega I(\Omega)=1, \ ~~ \  \mathrm{and} \ ~~ I(\Omega){\bf P} (\Omega)= 
\frac{1}{s_a}Tr(\rho^{s_a}{\bf s}_a).   \label{iomg}
\end{equation}

As for the polarization, if both particles $a$ and $b$ are unstable, it is suitable to observe secondary decays, say,
\begin{equation}
J ~ \to ~ a  (\to ~ a_1 ~ a_2) ~ b  (\to ~ b_1 ~ b_2). \label{ddca}
\end{equation}
Moreover, it is useful to introduce the helicity frame\cite{jw,ch0}, say, of $a$. In particular, in order to single out T-odd observables, we define, in the rest frame of $a$, the mutually orthogonal unit vectors
\begin{equation}
\hat{\bf z} = \frac{{\bf p}_a}{|{\bf p}_a|}, ~~~ \hat{\bf y} = \frac{{\bf k} \times \hat{\bf z}}{|{\bf k}\times\hat{\bf z}|}, ~~~
{\hat{\bf x}} = \hat{\bf y}\times \hat{\bf z},  \label{hrf}
\end{equation}
where ${\bf k}$ is, either the momentum of particle $b_1$ in the rest frame of $b$, or, in case of spinning and polarized $J$, the polarization ${\bf P}_i$ of the parent resonance. Correspondingly, we have three different components of the polarization:
\begin{eqnarray}
I(\Omega) P_L (\Omega)  &=&  \frac{1}{s_a}Tr(\rho^{s_a} s_z) = \frac{1}{s_a}\sum_{\lambda_a}\lambda_a \rho^{s_a}_{\lambda_a\lambda_a},
\\
I(\Omega) P_T (\Omega)  &=&  \frac{1}{s_a}Tr(\rho^{s_a} s_x) = \frac{1}{s_a}\sum_{\lambda_a}(C^+_{\lambda_a} \rho^{s_a}_{\lambda_a\lambda_a+1} + C^-_{\lambda_a} \rho^{s_a}_{\lambda_a\lambda_a-1}), \label{POLT}  
\\
I(\Omega) P_N (\Omega)  &=&  \frac{1}{s_a}Tr(\rho^{s_a} s_y)= 
\frac{-i}{s_a}\sum_{\lambda_a}(C^+_{\lambda_a} \rho^{s_a}_{\lambda_a\lambda_a+1} - C^-_{\lambda_a} \rho^{s_a}_{\lambda_a\lambda_a-1}), \label{POLN}
\end{eqnarray}
with
\begin{equation}
C^+_{\lambda_a} =  \frac{1}{2}\sqrt{(s_a+\lambda_a+1)(s_a-\lambda_a)}, \ ~~~~~ \  C^-_{\lambda_a} =  \frac{1}{2}\sqrt{(s_a+\lambda_a)(s_a-\lambda_a+1)}. 
\end{equation}
It is immediate to verify that $P_L$ and $P_T$ are T-even, while 
\begin{equation}
P_N \propto {\bf P}\cdot{\bf k}\times\hat{\bf z} \label{tpc}
\end{equation}
is T-odd. Indeed, again, the triple product (\ref{tpc}) characterizes a T-odd correlation, relative to the sequential decay (\ref{ddca}).

Note that there is some freedom in the choice of the vector ${\bf k}$, which induces differences in the azimuthal angle.

\subsection{T-even and T-odd asymmetries}

The effects of the polarization may be observed by means of given asymmetries. To this end, we start from the joint angular distribution of the decay (\ref{ddca}), with the variables relative to the decay of $b$ integrated out. It reads as
\begin{eqnarray}
I(\Omega,\Omega_a)&=& C \sum_{MM'}  \rho^{J}_{MM'} e^{i(M-M')\phi} \sum_{\lambda_a\lambda'_a} \sum_{\lambda_b} \Theta^J_{MM'\Lambda\Lambda'}(\theta) \nonumber
\\
&~& \times a^J_{\lambda_a\lambda_b} a^{J*}_{\lambda'_a\lambda_b}{\cal H}^{s_a}_{\lambda_a\lambda_a'}(\theta_a) 
e^{i(\lambda_a-\lambda_a')\phi_a}.  \label{jad}
\end{eqnarray}
Here we have set $\Omega_a$ $\equiv$ $(\theta_a,\phi_a)$ and 
\begin{equation}
C=\frac{1}{4\pi^2Js_a}, ~~~  \Theta^J_{MM'\Lambda\Lambda'}(\theta) = d^J_{M\Lambda}(\theta) d^J_{M'\Lambda'}(\theta), ~~~ 
{\cal H}^{s_a}_{\lambda_a\lambda_a'}(\theta_a) = \sum_{\lambda_1\lambda_2} \Theta^{s_a}_{\Lambda\Lambda'\mu\mu}(\theta_a) |a^{s_a}_{\lambda_1\lambda_2}|^2,
\end{equation}
with
\begin{equation}
\Lambda^{(')}= \lambda^{(')}_a-\lambda_b, ~~ \mu=\lambda_1-\lambda_2
\end{equation}
and $a^{s_a}$ being the helicity amplitudes of the decay $a ~~ \to ~~ a_1 ~~ a_2$; moreover we have used the relation\cite{ch0}
\begin{equation}
{\cal D}^J_{M\Lambda}(\Omega)= d^J_{M\Lambda}(\theta) e^{-i\Lambda\phi}.
 \end{equation}

Therefore, we define, according to Eqs. (\ref{POLT}) and (\ref{POLN}), the complementary asymmetries
\begin{equation}
I(\Omega) A_T(\Omega) = I_{T+}(\Omega)- I_{T-}(\Omega) ~~ \  \mathrm{and} \ ~~ I(\Omega) A_N(\Omega) = I_{N+}(\Omega)- I_{N-}(\Omega).
\end{equation}
Here $I_{T\pm}(\Omega)$ are the angular distributions in the half-space defined by $\hat{\bf x}\cdot{\bf p}_{a_1}$ $>(<)0$ and $I_{N\pm}(\Omega)$ those in the half-space $\hat{\bf y}\cdot{\bf p}_{a_1}$ $>(<)0$. 
Eq. (\ref{jad}) yields 
\begin{eqnarray}
I(\Omega) A_T(\Omega) &=& +C \sum_{MM'} \rho^{J}_{MM'} e^{i(M-M')\phi} \sum_{\lambda_a\lambda'_a}
\Phi_{\lambda_a\lambda_a'}{\cal K}^{s_a}_{\lambda_a\lambda_a'}\sum_{\lambda_b} 
{\cal R}^J_{\lambda_a\lambda'_a\lambda_b} \Theta^J_{MM'\Lambda\Lambda'}(\theta), \label{poltv}
\\
I(\Omega) A_N(\Omega) &=& -C \sum_{MM'}\rho^{J}_{MM'} e^{i(M-M')\phi} \sum_{\lambda_a\lambda'_a} \Phi_{\lambda_a\lambda_a'} {\cal K}^{s_a}_{\lambda_a\lambda_a'}\sum_{\lambda_b} 
{\cal I}^J_{\lambda_a\lambda'_a\lambda_b}\Theta^J_{MM'\Lambda\Lambda'}(\theta). \label{polnr}
\end{eqnarray}
Here 
\begin{eqnarray}
{\cal R}^J_{\lambda_a\lambda'_a\lambda_b} &=& \Re(a^J_{\lambda_a\lambda_b} a^{J*}_{\lambda'_a\lambda_b}), ~~~ 
{\cal I}^J_{\lambda_a\lambda'_a\lambda_b} = \Im(a^J_{\lambda_a\lambda_b} a^{J*}_{\lambda'_a\lambda_b}), ~~~ {\cal K}^{s_a}_{\lambda_a\lambda_a'} = \int_0^{\pi} d\theta_a \sin\theta_a {\cal H}^{s_a}_{\lambda_a\lambda_a'} (\theta_a), 
\nonumber \\
\Phi_{\lambda_a\lambda_a'}&=& \frac{4}{\Delta\lambda}\delta_{\Delta\lambda,2m+1}, ~~ m = 0,\pm1,\pm2, ..., ~~ \Delta\lambda=\lambda_a-\lambda_a'. \label{imgy} 
\end{eqnarray}
According to the results of Sect. 2, the complementary T-even and T-odd quantities are associated respectively to the real and imaginary part of the interference term $a^J_{\lambda_a\lambda_b} a^{J*}_{\lambda'_a\lambda_b}$. Furthermore, note that in this case integration over the azimuthal angle eliminates both the transverse and the normal asymmetry; T-even observables, without any T-odd counterpart, are the total width of the decay mode and the longitudinal polarization. 

If we integrate Eqs. (\ref{poltv}) and (\ref{polnr}) over $\Omega$, we get
\begin{eqnarray}
{\cal A}_T &=& +2\pi C \sum_M  \rho^{J}_{MM} \sum_{\lambda_a\lambda'_a}{\cal K}^{s_a}_{\lambda_a\lambda_a'} \Phi_{\lambda_a\lambda_a'} \sum_{\lambda_b}{\cal T}^J_{MM\Lambda\Lambda'}
{\cal R}^J_{\lambda_a\lambda'_a\lambda_b},
\\
{\cal A}_N &=& -2\pi C \sum_M  \rho^{J}_{MM} \sum_{\lambda_a\lambda'_a}{\cal K}^{s_a}_{\lambda_a\lambda_a'} \Phi_{\lambda_a\lambda_a'} \sum_{\lambda_b}{\cal T}^J_{MM\Lambda\Lambda'}
{\cal I}^J_{\lambda_a\lambda'_a\lambda_b}, \label{plin}
\end{eqnarray}
with 
\begin{equation}
{\cal T}^J_{MM\Lambda\Lambda'} = \int_0^{\pi} d\theta \sin\theta \Theta^J_{MM\Lambda\Lambda'}(\theta).
\end{equation}

Alternatively, we propose to study T-even and T-odd moments: 
\begin{eqnarray}
{\cal M}^m_T &=& +\int d\Omega\int d\Omega_a \sum_M\rho^{J}_{MM} I(\Omega,\Omega_a) \sin \theta_a \cos(m \phi_a), \\
{\cal M}^m_N &=& -\int d\Omega\int d\Omega_a \sum_M\rho^{J}_{MM} I(\Omega,\Omega_a) \sin \theta_a \sin(m \phi_a).
\end{eqnarray}
for $m$ = $\pm$(1,3,5,...). Calculations yield 
\begin{equation}
{\cal M}^m_{T(N)} = \pm2C \sum_M\rho^J_{MM} \sum_{\lambda_a\lambda_b} {\cal T}^J_{MM\Lambda\Lambda_m} 
{\cal R}^J_{\lambda_a\lambda_m \lambda_b}({\cal I}^J_{\lambda_a\lambda_m \lambda_b}){\cal K}^{s_a}_{\Lambda\Lambda_m}, 
\end{equation}
with
\begin{equation} 
\lambda_m = \lambda_a+m, ~~~ \Lambda_m = \Lambda+m.
\end{equation}
For $m$ = 1, these moments correspond to the mean values of, respectively, $\hat{\bf u}\cdot\hat{\bf x}$ and 
$\hat{\bf u}\cdot\hat{\bf y}$, where
\begin{equation}
\hat{\bf u} = \sin\theta_a \cos\phi_a \hat{\bf x} + \sin\theta_a \sin\phi_a \hat{\bf y}+ \cos\theta_a \hat{\bf z}. \label{pcmp}
\end{equation}
is the unit vector along the polarization of the particle $a$. 

\subsection{Applications}

\subsubsection{Strong and electromagnetic decays}

In this case, a parent resonance may induce in the decay products a transverse  and a normal  polarization, that is, both the (T-even) $\hat{\bf x}$-  and the (T-odd) $\hat{\bf y}$-component. This is due to interference between spin-flip and non-flip amplitude in the final state interactions (FSI) and it is in agreement with parity conservation. 
 
As for strong decays, according to the assumptions made in Subsect. 3.2, it is reasonable to assume that the spin dependent effects are sizable for $p_{cm}$ $\leq$ 1 $GeV/c$, while they become negligibly small for $p_{cm}$ $\geq$ 1.5 $GeV/c$. Even, this bound may be conservative, in that, the greater the mass of the decay products, the smaller the spin flip probability. 
Therefore the phase differences between helicity amplitudes $a^J$ with different helicities, the polarization and the corresponding asymmetry may be detected, possibly, for $p_{cm}$ $\leq$ 1 $GeV/c$, but tend to disappear for higher momenta.

As an example, consider the decays  
\begin{equation}
N(1875) ~~ \to ~ N ~~ \omega ~~~~ \mathrm{and}~~~~ N(1875) ~~ \to ~ \Sigma ~~ K. \label{strg}
\end{equation}
The values of $p_{cm}$ are respectively 371 and 384 $MeV/c$; therefore the polarization of the $\omega$ meson, or of the final baryon if unstable, is detectable, by observing a secondary decay of the final products.

\subsubsection{Semi-Leptonic Weak decays}

In a decay of the type (\ref{dcy}), like 
\begin{equation}
\Lambda_b ~~ \to ~ \Lambda_c ~~ (\to ~ \Lambda ~\pi)~~ l ~ \nu_l ~~~ \mathrm{and} ~~~ n ~~ \to ~ p ~~ e ~ {\bar \nu}_e, \label{slpt}
\end{equation} 
a T-odd observable necessarily implies TRV, due to a phase in the Lagrangian, since the FSI are absolutely negligible\cite{wfs1}. We propose a T-odd observable for each decay.

A) For the semi-leptonic decay of $\Lambda_b$\cite{edaj}, we suggest the correlation 
\begin{equation}
C_{sl} = {\bf u}\cdot {\bf p}_{\Lambda_c}\times {\bf p}_l, \label{lmbd}
\end{equation}
where ${\bf p}_{\Lambda_c}$ and ${\bf p}_l$ are the momenta of, respectively, $\Lambda_c$ and the charged lepton $l$, while ${\bf u}$ is either the polarization of $\Lambda_b$, if any, or the momentum of $\Lambda$ (or $\pi$) in the secondary decay of $\Lambda_c$.

B) For polarized neutron\cite{koz,bdk} decay, a possible correlation reads as
\begin{equation}
C_n = {\bf P}\cdot {\bf p}_p\times {\bf p}_e, \label{pimu}
\end{equation}
where ${\bf P}$ is the polarization vector of the neutron.

\subsubsection{Non-Leptonic Weak Decays}

In this kind of decay, a non-trivial T-odd asymmetry may be due to FSI\cite{szki,swf,chua} or/and to TRV\cite{sha}. Indeed, given two different helicity amplitudes, generally the relative phase consists of the contribution of the FSI, say $\delta$, and of a weak phase, $\psi$, that causes TRV, as discussed in Subsect. 2.3. In order to disentangle the two effects, one has to compare the asymmetry, and more generally any observable, with the CP-conjugated one. Given the complementary observables
\begin{equation} 
O_e = F\cos(\delta+\psi) ~~~ \mathrm{and}~~~  O_o = F\sin(\delta+\psi),
\end{equation} 
where $F$ is a real number, we define the CP-odd differences
\begin{equation} 
\Delta O_e = O_e-\bar{O}_e = -2F\sin\delta \sin\psi ~~~ \mathrm{and} ~~~ \Delta O_o = O_o-\bar{O_o} = 2F\cos\delta \sin\psi, \label{cpcj}
\end{equation} 
where $\bar{O}_e$ and $\bar{O}_o$ are the CP-conjugated observables. This indicates that the T-odd observable is more convenient in the cases when the strong phase is too small. Indeed, Eqs. (\ref{cpcj}) imply that TRV, if any, can be detected by the T-odd observable $\Delta O_o$ for all values of $\delta$, while the  T-even one, $\Delta O_e$, demands both phases, $\delta$ and $\psi$, to be sizable\cite{wa}.

However, in some cases, it is possible to exclude the consequences of strong FSI on the phase. Indeed, as illustrated in Subsect. 3.2 and 4.3.1, such interactions produce a phase difference that is likely to disappear for $p_{cm}$ $>$ 1.5 $GeV/c$. Under this condition, a non-zero asymmetry implies a TRV.

As examples of non-leptonic decays, we consider 
\begin{eqnarray}
&\Lambda_b& \to ~ \Lambda ~~ (\to ~ p ~\pi^-)~~ J/\psi ~~ (\to ~ \mu^+ ~\mu^-)\cite{acl,dsa00}, \label{nlp1}
\\
&\Lambda_b& \to ~ \Lambda_c ~~ (\to ~ \Lambda ~\pi^+)~~ \pi^- ~~ (\to ~ \bar{\nu}_{\mu} ~\mu^-), \label{nlp2}
\end{eqnarray}
for which we propose triple products of the type 
\begin{equation}
C_{nl} = {\bf v}\cdot {\bf p}_B \times {\bf p}_{\mu}. \label{jpsi} 
\end{equation}
In this case, again, ${\bf v}$ may be the polarization of $\Lambda_b$ or the momentum of the proton or of the pion; moreover, ${\bf p}_B$ is the momentum of $\Lambda_{(c)}$. The spin-dependent FSI are negligible for both decays, since the corresponding values of $p_{cm}$ are respectively 1.741 and 2.342 $GeV/c$; therefore, if a non-trivial correlation is found, it is due to TRV. 

\section{Conclusions}

We defined the time reversal operator, $T$, as the product of a linear and an anti-linear operator, which induces simplifications in the applications where $T$ is involved. Moreover, in order to describe the effects of $T$ in the evolution of a physical process, we introduced a correlator between two intermediate or final states, such that some observables relative to that process can be regarded as the real and the imaginary part of this correlator. This led us to proving that, if time reversal invariance holds, and if a complete sum over the final states is not performed, these observables are respectively T-even and T-odd, enabling us to define systematical pairs of these observables. Similar pairs can be defined also in the case when time reversal invariance is violated. We drew from these results consequences on processes where spinning particles are involved.

Indeed, first of all, we revisited various situations of scattering or collisions in light of our general treatment: we showed that, when only strong or/and electromagnetic interactions are involved, the spin-dependent interactions produce T-odd terms, in particular, a T-odd polarization, even when the initial particles are unpolarized. 

Analogously, we predicted a transverse and a normal polarization - a typical pair of T-even and T-odd observables - of the products in a strong or electromagnetic two-body decay, even from an unpolarized parent resonance, provided the decay is not too far from threshold. Such components of the polarization can be revealed, for example, by means of suitable asymmetries that we suggested.

In the case of non-leptonic weak decays, this effect may be superimposed to that of TRV. But, as in the case of strong decays, the spin dependent FSI become negligibly small if the decay occurs sufficiently far from threshold; therefore, in these cases, if, in the decay of an unpolarized resonance, a normal or transverse polarization (or asymmetry) of the decay products is measured, it is due to TRV. This last conclusion can be drawn as well in the case of a semi-leptonic decay\cite{bm98}. 

\vskip 1 true cm

\appendix{\large \bf Appendix}
\vskip 0.30cm

The components of the orbital angular momentum read, in polar coordinates, as 
\begin{equation}
l_{\pm}= e^{\pm i\phi} (\pm \frac{\partial}{\partial \theta}+i\cot\theta\frac{\partial}{\partial \phi}), \ ~~~~ \
l_z=-i\frac{\partial}{\partial \phi}. \label{oam}
\end{equation}
But  
\begin{equation}
{\bf l}\cdot {\bf s} = \frac{1}{\sqrt{2}}(l_+s_-+ l_-s_+)+l_zs_z, \ ~~~ \
\mathrm{with} \ ~~~ \ s_{\pm} = \frac{1}{\sqrt{2}}(s_x \pm is_y).
\end{equation}
Then
\begin{equation}
{\bf l}\cdot {\bf s} P_l(cos\theta)= i(-\sin\phi s_x+\cos\phi s_y) P_l^1(cos\theta)= i {\hat{\bf n}}\cdot {\bf s} P^1_l(cos\theta), 
\end{equation}
where
\begin{equation}
\hat{\bf n} =\frac{{\bf p}\times{\bf p}'}{|{\bf p}\times{\bf p}'|}.
\end{equation}

\vskip 1 true cm

\end{document}